\documentclass[conference]{IEEEtran}
\IEEEoverridecommandlockouts

\usepackage{cite}
\usepackage{amsmath,amssymb,amsfonts}
\usepackage{algorithmic}
\usepackage{graphicx}
\usepackage{textcomp}
\usepackage{xcolor}
\usepackage{booktabs}
\usepackage{array}
\usepackage{tikz}
\usepackage{pgfplots}
\pgfplotsset{compat=1.18}
\usetikzlibrary{arrows.meta,shapes.geometric}
\usepackage{float}
\usepackage{hyperref}

\definecolor{cloudcol}{RGB}{0,128,128}
\definecolor{otacol}{RGB}{128,0,128}
\definecolor{seccol}{RGB}{204,102,0}
\definecolor{aicol}{RGB}{0,153,204}
\definecolor{appcol}{RGB}{34,139,34}
\definecolor{commcol}{RGB}{30,80,180}
\definecolor{safecol}{RGB}{200,30,30}
\definecolor{halcol}{RGB}{139,90,43}

\graphicspath{{./}}

\begin{document}

\title{AI-Enabled BMS Architecture with Security-by-Design\\
and Systematic TARA per ISO/SAE~21434}

\author{%
\IEEEauthorblockN{Constantin-Laurentiu Paraschiv}
\IEEEauthorblockA{Dept.\ of Telecommunications\\
\textit{National University of Science}\\
\textit{and Technology POLITEHNICA Bucharest}\\
Bucharest, Romania\\
cparaschiv3112@stud.acs.upb.ro}
\and
\IEEEauthorblockN{Marius-Constantin Vochin}
\IEEEauthorblockA{Dept.\ of Telecommunications\\
\textit{National University of Science}\\
\textit{and Technology POLITEHNICA Bucharest}\\
Bucharest, Romania\\
marius.vochin@upb.ro}
\thanks{The authors acknowledge the support of the Erasmus+ Blended Intensive
Program \emph{Automotive Cybersecurity Academy}, held at Technische Hochschule
Mittelhessen, Giessen, Germany, in 2025.}
}

\IEEEpubid{\raisebox{-2\baselineskip}{\parbox[t]{\textwidth}{\scriptsize\raggedright
\copyright{}~2026 IEEE. Personal use of this material is permitted. Permission
from IEEE must be obtained for all other uses, in any current or future media,
including reprinting/republishing this material for advertising or promotional
purposes, creating new collective works, for resale or redistribution to servers
or lists, or reuse of any copyrighted component of this work in other works.\\[2pt]
This is the accepted version of the paper published in the 2026 International
Conference on Smart Systems and Technologies (SST), Osijek, Croatia.
DOI: \href{https://doi.org/10.1109/SST70104.2026.11821694}{10.1109/SST70104.2026.11821694}}}}

\maketitle
\IEEEpubidadjcol

\begin{abstract}
This paper presents a security-by-design Battery Management System (BMS)
architecture derived from a systematic Threat Analysis and Risk Assessment
(TARA) performed according to ISO/SAE~21434. The proposed platform is analyzed
across 14~assets, including communication links, sensing components, control
units, actuators, and backend interfaces. The assessment retains
47~high-severity threat scenarios, consisting of 28~Critical and 19~High risks.
From these results, 11~cybersecurity goals are derived and mapped to an
eight-layer software architecture covering Controller Area Network Flexible
Data-rate (CAN-FD) authentication, replay protection, Hardware Security Module
(HSM)-backed secure boot, authenticated diagnostics, Artificial Intelligence
(AI)-supported anomaly detection, secure Over-the-Air (OTA) updates, and
protected cloud telemetry. The proposed design provides design-time coverage for
the retained threats through explicit mappings between threat scenarios,
cybersecurity goals, and architectural countermeasures. The AI layer remains
advisory and does not override the ISO~26262-oriented Safety Layer. The paper contributes a traceable
BMS reference architecture and identifies the validation steps required before
deployment.
\end{abstract}

\vspace{2pt}
\noindent{\small\bfseries\itshape Keywords-Battery Management System,
cybersecurity, HSM, intrusion detection, ISO~26262, ISO/SAE~21434, OTA updates,
TARA.}
\vspace{2pt}

\section{Introduction}

Battery Management Systems have evolved from protection units into cyber-physical
controllers responsible for high-voltage safety, state estimation, thermal
regulation, diagnostics, charging coordination, and backend
communication~\cite{10985820}. In electric vehicles, the BMS influences
safety-critical functions such as contactor control, overvoltage and undervoltage
protection, thermal shutdown, insulation monitoring, and fault handling.

This evolution increases the cybersecurity relevance of the BMS. Controller Area
Network Flexible Data-rate (CAN-FD) communication, Unified Diagnostic Services
(UDS) diagnostics, firmware updates, ISO~15118-20 Plug\&Charge
(P\&C)~\cite{ISO15118-20:2022}, and cloud telemetry introduce interfaces that can
affect both security and safety. A forged message, a manipulated sensor value, an
unauthorized firmware image, or an untrusted backend connection may lead to
incorrect state estimation, uncontrolled high-voltage disconnection, suppression
of a safety response, or thermal runaway~\cite{10891765}.

ISO/SAE~21434 provides a process for automotive cybersecurity
engineering~\cite{10200490}, while ISO~26262 addresses functional
safety~\cite{iso26262}. In this paper, \emph{cybersecurity engineering} denotes
the ISO/SAE~21434 process activities, namely asset identification, TARA, and the
definition of cybersecurity goals, whereas \emph{security-by-design} denotes the
architectural principle of embedding the resulting countermeasures into the
system architecture from the outset rather than adding them retroactively.
However, many BMS architectures describe security mechanisms without showing how
these mechanisms are derived from specific threat scenarios and cybersecurity
goals. This paper addresses that traceability problem by deriving a layered BMS
architecture from a systematic TARA.

The paper defines the target BMS architecture and its interfaces, including
sensing, insulation monitoring, thermal control, pyrotechnic disconnect (PIRO)
actuation, charging, diagnostics, and backend connectivity, then applies an
ISO/SAE~21434-oriented TARA that retains 47~high-severity threat scenarios across
14~assets. These yield 11~cybersecurity goals mapped to an eight-layer software
architecture. The Artificial Intelligence (AI) component is an advisory
monitoring layer for sensor consistency checking and CAN-FD anomaly detection,
while safety-critical actuation stays with the Safety Layer. The architecture is
then discussed against centralized, modular, and distributed BMS baselines.
\section{Related Work}
\label{sec:related}

Prior work on BMS architectures has investigated centralized, modular,
distributed, and wireless topologies~\cite{schartel2022analysis,VYKUNTARAO20231538,batteries11050175,wirelessBMS2021},
focusing mainly on scalability, monitoring, and balancing~\cite{10985820}. These
studies are useful from a functional perspective, but they rarely connect
architectural decisions to a complete cybersecurity risk assessment.

BMS cybersecurity studies have identified threats such as sensor spoofing,
firmware manipulation, denial of service, diagnostic abuse, telemetry leakage,
and attacks on in-vehicle communication~\cite{10891765}.
CAN-based systems are known to lack native message authentication, which makes
spoofing, replay, and injection attacks relevant for safety-critical
communication paths. However, most existing work either remains at the
threat-modeling level or proposes individual mechanisms without a full
TARA-to-architecture mapping.

TARA methods based on ISO/SAE~21434 have been studied for connected
vehicles~\cite{11045291}, automated driving~\cite{10200490}, heavy-duty
platforms~\cite{RAHIMI2025128441}, and automotive predictive
maintenance~\cite{paraschiv2026predictive}. Still, BMS-specific applications remain
limited. A BMS combines cybersecurity exposure with direct control over
high-voltage energy, thermal behavior, contactors, and charging interfaces. For
this reason, cybersecurity goals must be traced to concrete BMS layers and not
treated as isolated additions~\cite{iso26262,hara}.

AI-based BMS methods are also increasingly used for state-of-charge and
state-of-health (SOC/SOH) estimation, degradation modeling, and anomaly
detection~\cite{paraschiv2024bms}. In the proposed architecture, AI is included only as an advisory
monitoring layer. It can support diagnostics and anomaly detection, but it cannot
override deterministic safety logic~\cite{iso26262-2012}.

\section{Proposed BMS Hardware Architecture}
\label{sec:hw-arch}

\begin{figure*}[t]
  \centering
  \includegraphics[width=\textwidth]{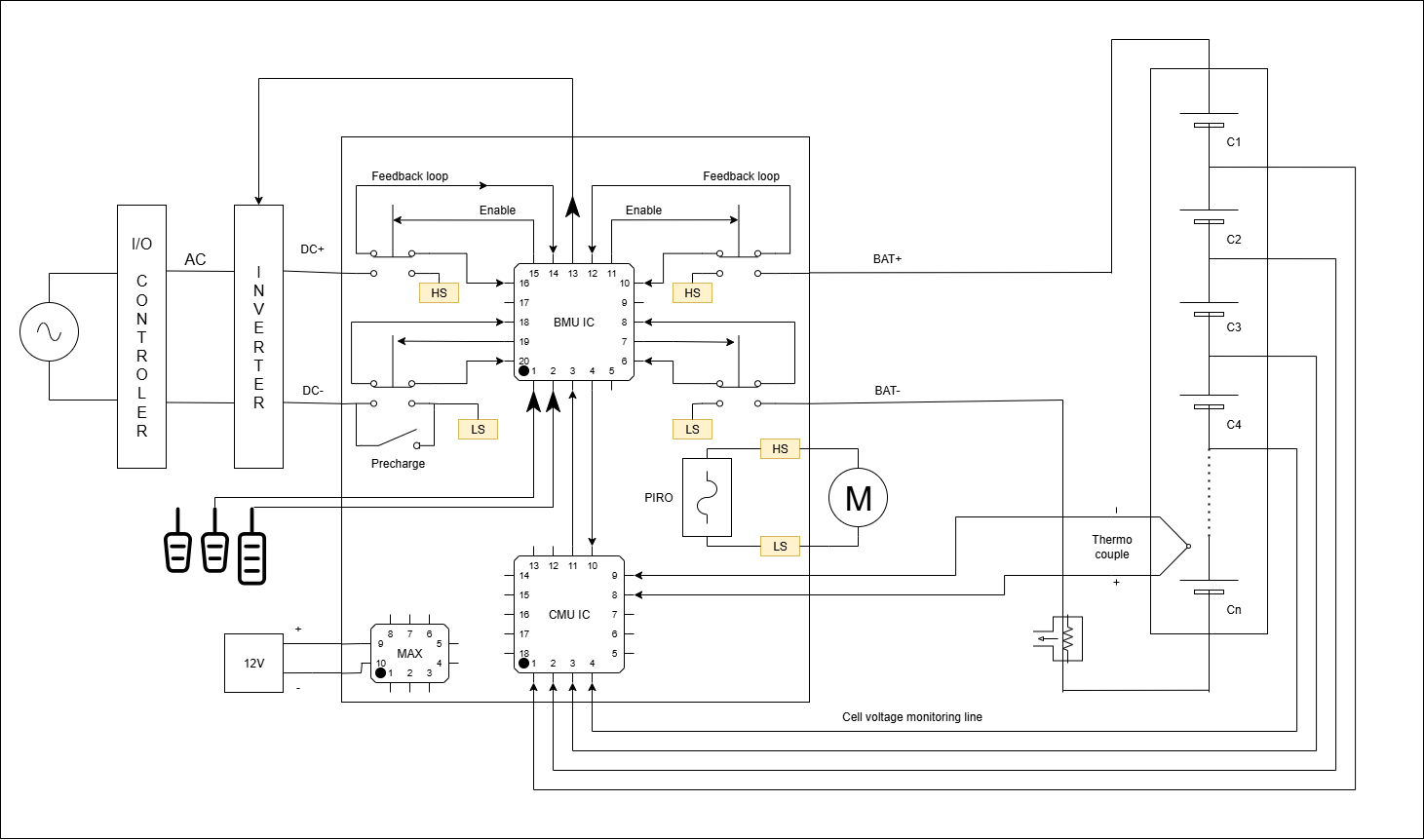}
  \caption{Proposed BMS hardware architecture. Central controller (BMU) supervises
           CMU daisy chain, IMD, contactors, PIRO, and cooling via CAN-FD.}
  \label{fig:arch-hw}
\end{figure*}

The proposed architecture (Fig.~\ref{fig:arch-hw}) is organized around a Battery
Management Unit (BMU), which coordinates Cell Monitoring Units (CMUs), current,
voltage, and temperature sensing, insulation monitoring through an Insulation
Monitoring Device (IMD), contactor control, PIRO actuation, cooling, diagnostics,
charging, and backend communication.

The CMUs provide module-level voltage and temperature measurements through an
isolated communication path~\cite{VYKUNTARAO20231538}. The BMU uses these
measurements for state estimation, balancing~\cite{batteries11050175}, fault
detection, and safety monitoring. The Vehicle Control Unit (VCU) provides the
interface to the vehicle-level control logic, while the Input/Output (IO)
Controller handles charging-related functions, contactor sequencing, and
ISO~15118-20 communication~\cite{ISO15118-20:2022}. Diagnostics and reprogramming
are performed through UDS and Diagnostics over Internet Protocol (DoIP), while
internal communication relies on CAN-FD.

An on-chip Hardware Security Module (HSM) is included at BMU level. It provides
protected key storage, Advanced Encryption Standard Cipher-based Message
Authentication Code (AES-CMAC) computation for authenticated CAN-FD
communication, Elliptic Curve Digital Signature Algorithm (ECDSA)-based firmware
verification, and support for secure external communication. Raw cryptographic
keys are not exposed to application software.

A separate design decision concerns the PIRO path. Since the pyrotechnic fuse
is an irreversible safety-critical actuator, activation is not based only on a
shared CAN-FD command. The proposed architecture uses a dedicated hardwired
path with dual confirmation from the BMU and an independent safety monitor,
reducing dependence on any single communication or software element.

\section{Threat Analysis and Risk Assessment}
\label{sec:tara}

\subsection{Methodology}

The TARA follows ISO/SAE~21434 principles~\cite{10200490,11045291}. Assets are
grouped into communication links and hardware or software components. The
communication assets include the main CAN-FD paths between the BMU and other
BMS-related units. Component assets include the BMU, CMU, VCU, IO~Controller,
sensors, cooling unit, and PIRO-related hardware. The assumed adversary has
logical access to the in-vehicle network, for example through a compromised ECU,
an OBD-II interface, a telematics or charging connection, or a tampered service
tool, but does not have unlimited time for physical disassembly of the pack.

For each asset, damage scenarios are identified and then structured using STRIDE
(Spoofing, Tampering, Repudiation, Information disclosure, Denial of service, and
Elevation of privilege). Impact is evaluated across safety, financial,
operational, and privacy categories. Attack feasibility is evaluated using
elapsed time, required expertise, system knowledge, window of opportunity, and
required equipment. The impact and feasibility values are combined into a risk
rating~\cite{RAHIMI2025128441}. Scenarios rated Risk~4 or Risk~5 are retained for
mandatory treatment in the architecture.

To indicate the relative likelihood of each threat, the five feasibility factors
above are aggregated into a qualitative attack-feasibility level (High, Medium,
or Low) per asset, reported in the last column of Table~\ref{tab:tara_summary}.
Communication-link threats are rated High because CAN-FD lacks native
authentication and can be reached over the in-vehicle network, whereas hardware
tampering at sensor or actuator level is rated Low because it requires physical
access and specialist equipment. These levels are derived from the same
ISO/SAE~21434 method rather than from measured incident statistics; quantitative
probabilities of occurrence and detection times are left to the experimental
validation discussed in Section~\ref{sec:limitations}. At runtime, the
likelihood of a successful undetected attack is further reduced by the
anomaly-based intrusion detection in the AI monitoring layer (L5).

To make the scoring chain reproducible, Table~\ref{tab:tara_worked} works two
representative scenarios end-to-end: one communication link (A5, spoofed PIRO
activation) and one component (B2, malicious CMU firmware). Each impact category
is rated Severe/Major/Moderate/Negligible and the five feasibility factors are
mapped to an aggregated High/Medium/Low attack feasibility; the overall impact
and feasibility are then combined through the risk matrix into a Risk~1--5 value.
The same procedure produces every entry of Table~\ref{tab:tara_summary}.

\begin{table}[t]
\centering
\caption{Worked TARA Scoring Examples (ISO/SAE~21434)}
\label{tab:tara_worked}
\scriptsize
\renewcommand{\arraystretch}{1.2}
\setlength{\tabcolsep}{4pt}
\begin{tabular}{@{}l l l@{}}
\toprule
\textbf{Scoring step} & \textbf{A5: spoofed PIRO} & \textbf{B2: CMU firmware} \\
\midrule
Damage scenario        & Forced HV disconnect & Masked overheat \\
Impact (S/F/O/P)       & Sev/Maj/Maj/Neg      & Sev/Maj/Mod/Neg \\
\textbf{Overall impact}& \textbf{Severe}      & \textbf{Severe} \\
Feasibility factors    & Days, Proficient,    & Months, Expert, \\
(time/exp./know./      & Restricted,          & Confidential, \\
\,window/equip.)       & Unlimited, Standard  & Moderate, Special. \\
\textbf{Attack feas.}  & \textbf{High}        & \textbf{Medium} \\
\midrule
\textbf{Risk (Imp.\,$\times$\,Feas.)} & \textbf{5 (Critical)} & \textbf{4 (High)} \\
\bottomrule
\end{tabular}
\end{table}

\subsection{TARA Results}

The assessment retains 47~high-severity threat scenarios across 14~assets:
28~Critical and 19~High (Table~\ref{tab:tara_summary}). Under the assumptions
used in this study, the main risk driver is the lack of native authentication
on CAN-FD links, combined with the safety impact of battery-related failures.


\begin{table*}[t]
\centering
\caption{TARA Summary: High and Critical Threats per BMS Asset (ISO/SAE~21434 STRIDE)}
\label{tab:tara_summary}
\scriptsize
\renewcommand{\arraystretch}{1.15}
\setlength{\tabcolsep}{3.5pt}
\begin{tabular}{@{}l l l c c c c l@{}}
\toprule
\textbf{ID} & \textbf{Asset} & \textbf{STRIDE Categories} & \textbf{Crit.} & \textbf{High} & \textbf{Tot.} & \textbf{Feas.} & \textbf{Primary CGs} \\
\midrule
\multicolumn{8}{@{}l}{\textit{Communication Links (CAN-FD, no native authentication)}} \\
A1 & Current Sensor $\rightarrow$ BMU       & Sp, Ta, Re, DoS & 2 & 2 & 4 & High & CG-01, CG-02, CG-03, CG-11 \\
A2 & Voltage Mon. $\rightarrow$ CMU          & Sp, Ta, Re, DoS & 3 & 1 & 4 & High & CG-01, CG-02, CG-03, CG-11 \\
A3 & Temperature $\rightarrow$ CMU           & Sp, Ta, Re, DoS & 3 & 1 & 4 & High & CG-01, CG-02, CG-03, CG-11 \\
A4 & BMU $\rightarrow$ Cooling Unit          & Ta, Sp, Re, DoS & 4 & 0 & 4 & High & CG-01, CG-02, CG-03, CG-10 \\
A5 & BMU $\rightarrow$ PIRO                  & Sp, Ta, Re, DoS & 4 & 0 & 4 & High & CG-01, CG-02, CG-10 \\
\midrule
\multicolumn{8}{@{}l}{\textit{Components}} \\
B1 & BMU (Battery Management Unit)          & Ta, EoP, DoS    & 0 & 3 & 3 & Med & CG-04, CG-05, CG-03 \\
B2 & CMU (Cell Monitoring Unit)             & Ta, Sp, DoS     & 2 & 1 & 3 & Med & CG-04, CG-11 \\
B3 & VCU (Vehicle Control Unit)             & EoP, Ta, ID     & 0 & 3 & 3 & Med & CG-05, CG-06 \\
B4 & IO Controller                          & Ta, Sp, DoS     & 0 & 3 & 3 & Med & CG-07, CG-11 \\
B5 & Voltage Mon.\ (sensor HW)              & Ta (×3)         & 1 & 2 & 3 & Low & CG-07, CG-08, CG-09 \\
B6 & Temperature Sensor (HW)               & Ta (×2), Sp     & 2 & 1 & 3 & Low & CG-07, CG-08 \\
B7 & Current Sensor (HW)                   & Ta (×2), DoS    & 2 & 1 & 3 & Low & CG-07, CG-08 \\
B8 & Cooling Unit                           & Ta, DoS, Sp     & 3 & 0 & 3 & Med & CG-04, CG-10 \\
B9 & PIRO (Pyro Fuse)                        & Sp, Ta, ID      & 2 & 1 & 3 & Low & CG-10, CG-09 \\
\midrule
 & \textbf{Total} & & \textbf{28} & \textbf{19} & \textbf{47} & & \\
\bottomrule
\multicolumn{8}{@{}l}{\footnotesize Sp=Spoofing, Ta=Tampering, Re=Replay, ID=Info.\ Disclosure, DoS=Denial of Service, EoP=Elevation of Privilege.} \\
\multicolumn{8}{@{}l}{\footnotesize Crit.=Critical (Risk~5), High=High (Risk~4). Impact/feasibility per ISO/SAE~21434 five-factor method.} \\
\multicolumn{8}{@{}l}{\footnotesize Feas.=qualitative attack-feasibility level for the dominant (worst-case) attack path of each asset, aggregated from the five feasibility factors.} \\
\end{tabular}
\end{table*}

\begin{figure}[t]
\centering
\begin{tikzpicture}
\begin{axis}[
  xbar stacked,
  width=0.93\columnwidth, height=6.2cm,
  bar width=5pt,
  xmin=0, xmax=5,
  xtick={0,1,2,3,4,5},
  xlabel={Number of Threats},
  ytick=data,
  yticklabels={
    A1: BMU-VCU, A2: BMU-CMU, A3: BMU-IOC,
    A4: BMU-Cool, A5: BMU-PIRO,
    B1: BMU, B2: CMU, B3: VCU,
    B4: IOC, B5: V-Sens, B6: T-Sens,
    B7: I-Sens, B8: Cool.Unit, B9: PIRO},
  yticklabel style={font=\scriptsize},
  xlabel style={font=\scriptsize},
  tick label style={font=\scriptsize},
  legend style={at={(0.98,0.02)}, anchor=south east,
                font=\scriptsize, draw=none,
                legend columns=1},
  legend cell align={left},
  every axis plot/.append style={draw=none},
]
\addplot[fill=safecol!85, draw=none] coordinates {
  (2,0)(3,1)(2,2)(4,3)(4,4)
  (1,5)(2,6)(1,7)(1,8)(1,9)(1,10)(1,11)(2,12)(3,13)};
\addplot[fill=commcol!70, draw=none] coordinates {
  (2,0)(1,1)(2,2)(0,3)(0,4)
  (2,5)(1,6)(2,7)(2,8)(2,9)(2,10)(2,11)(1,12)(0,13)};
\legend{Critical (Risk 5), High (Risk 4)}
\end{axis}
\end{tikzpicture}
\caption{Critical and High threats per asset. Communication links A4 and A5 carry
         exclusively Critical threats; component B2 (CMU) and B8 (Cooling Unit)
         dominate at the component level.}
\label{fig:threats-bar}
\end{figure}
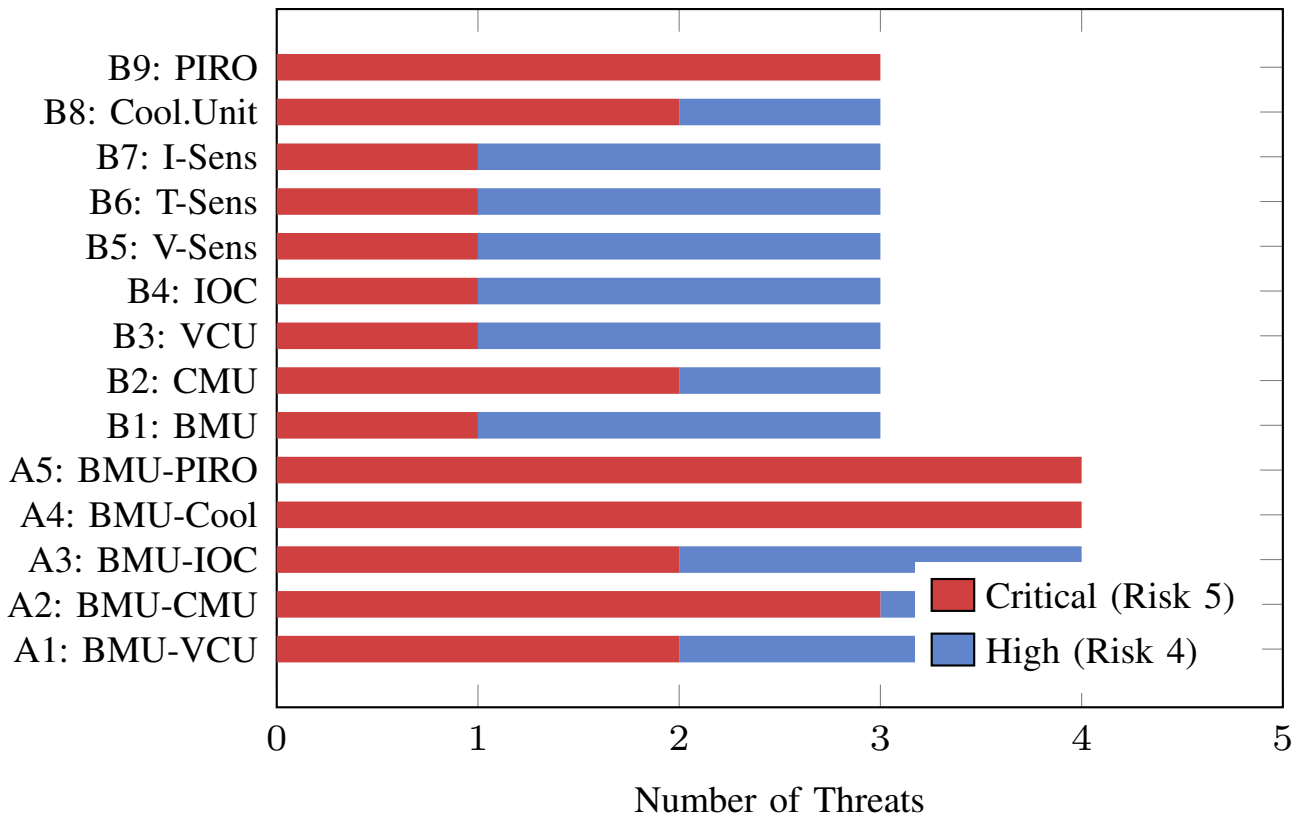

The highest-risk communication paths are the BMU-to-PIRO and BMU-to-cooling
links. A compromised PIRO path may cause uncontrolled high-voltage disconnection
or suppress a required safety action. A compromised cooling path may contribute
to overheating or thermal runaway. At component level, the CMU chain and cooling
unit are important because manipulated measurements or cooling commands may
affect downstream decisions (Fig.~\ref{fig:threats-bar}).

\subsection{Cybersecurity Goals}

The retained threats are grouped into 11~cybersecurity goals
(Table~\ref{tab:csgoals}): message authentication, replay protection, bus-level
containment, secure boot, authenticated diagnostics, encrypted telemetry,
sensor cross-validation, EMI hardening, supply-chain validation, PIRO channel
integrity, and intrusion detection. Each goal is mapped to one or more
countermeasures and to the architectural layer responsible for implementation.
This mapping is used as the basis for the proposed software architecture.

\begin{table*}[t]
\centering
\caption{Cybersecurity Goals, Countermeasures, and Assurance Levels}
\label{tab:csgoals}
\scriptsize
\renewcommand{\arraystretch}{1.15}
\setlength{\tabcolsep}{3.5pt}
\begin{tabular}{@{}l p{2.8cm} p{5.8cm} p{2.4cm} c@{}}
\toprule
\textbf{CG} & \textbf{Cybersecurity Goal} & \textbf{Technical Countermeasure} & \textbf{Threats Addressed} & \textbf{CAL} \\
\midrule
CG-01 & Message Authentication    & Truncated AES-128 CMAC on safety-critical CAN-FD frames following AUTOSAR SecOC; keys managed by HSM. & T-Ax-1/2 (all links) & CAL~4 \\
CG-02 & Replay Protection         & SecOC freshness value: low-order counter bits transmitted, full value held in state; receiver rejects stale/duplicate frames. & T-Ax-3 (all links) & CAL~4 \\
CG-03 & Bus Guardian              & HW bus guardian limits per-node injection rate; error flooding triggers safe-state. & T-Ax-4, T-B1/2/4-3 & CAL~3 \\
CG-04 & Secure Boot \& FW Signing & ECDSA-256 signature via HSM before activation; dual-bank bootloader with rollback. & T-B1-1, T-B2-1, T-B8-1 & CAL~4 \\
CG-05 & Authenticated Diagnostics & UDS challenge-response; role-based access (read-only, calibration, reprogram). & T-B1-2, T-B3-1 & CAL~3 \\
CG-06 & Encrypted Telemetry       & TLS~1.3 + mutual certificate authentication on VCU-to-backend and OBD channels. & T-B3-3 & CAL~2 \\
CG-07 & Sensor Cross-Validation   & AI electrochemical models cross-check V/I/T; deviations trigger safe state. & T-B5/6/7-1/2/3 & CAL~3 \\
CG-08 & EMI Hardening             & Differential routing, ADC input filtering, shielded enclosures; CISPR~25 Class~5. & T-B5-2, T-B6-2, T-B7-1/2 & CAL~3 \\
CG-09 & Supply Chain Validation   & IC authentication at goods-in; golden-reference testing for AFE and pyro ICs. & T-B5-3, T-B6-3, T-B9-1 & CAL~2 \\
CG-10 & PIRO Channel Integrity    & Dedicated authenticated hardwired line; dual confirmation (BMU + safety monitor). & T-A5-1/2/3/4, T-B9-1/2/3 & CAL~4 \\
CG-11 & Intrusion Detection (IDS) & Anomaly-based IDS on BMU monitors CAN traffic entropy and payload statistics. & All T-Ax-x, T-B2-2, T-B4-2 & CAL~3 \\
\bottomrule
\multicolumn{5}{@{}l}{\footnotesize CAL=Cybersecurity Assurance Level; IDS=Intrusion Detection System;
EMI=Electromagnetic Interference; TLS=Transport Layer Security;} \\
\multicolumn{5}{@{}l}{\footnotesize AFE=Analog Front End; MAC=Message Authentication Code.} \\
\multicolumn{5}{@{}p{17cm}}{\footnotesize CAL follows the ISO/SAE~21434 Cybersecurity Assurance Level,
assigned from the impact and dominant attack vector of the threats each goal addresses; it is used here as an indicative target, not a formal CAL assessment.} \\
\end{tabular}
\end{table*}

\section{Security-by-Design Software Architecture}
\label{sec:arch}

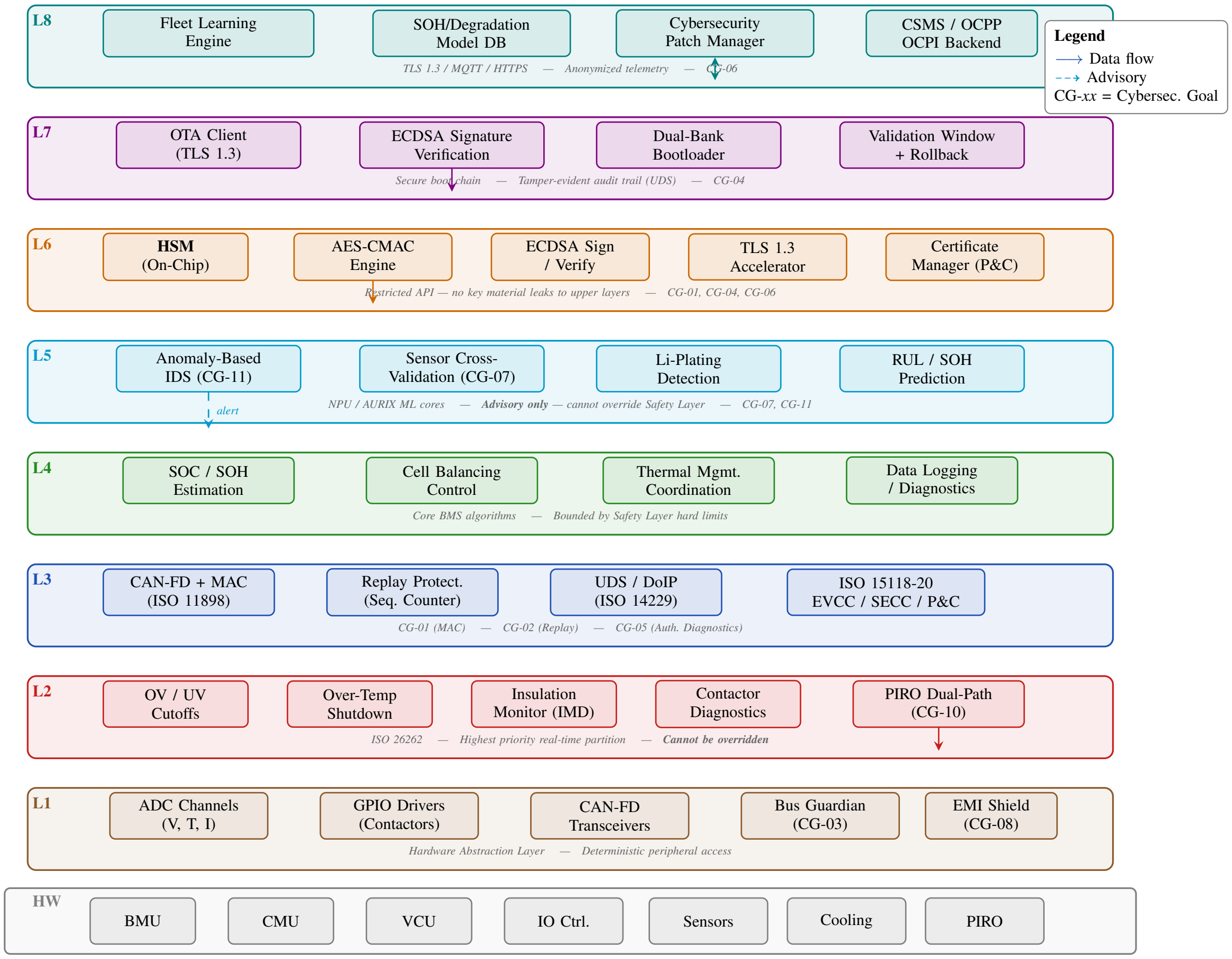
\begin{figure*}[!t]
\centering
\begin{tikzpicture}[scale=0.82, transform shape,
    every node/.style={},
    layer/.style={
        draw=#1, fill=#1!8, rounded corners=3pt,
        minimum width=16.5cm, minimum height=1.25cm,
        font=\footnotesize, align=center, line width=0.6pt
    },
    block/.style={
        draw=#1, fill=#1!15, rounded corners=2pt,
        minimum height=0.7cm, font=\scriptsize, align=center,
        line width=0.5pt, inner sep=3pt
    },
    layerlabel/.style={
        font=\scriptsize\bfseries, text=#1, anchor=west
    },
    note/.style={
        font=\tiny\itshape, text=black!60, align=center
    },
    hwblock/.style={
        draw=gray, fill=gray!15, rounded corners=2pt,
        minimum height=0.7cm, font=\scriptsize, align=center,
        line width=0.5pt, inner sep=3pt
    }
]


\node[layer=cloudcol] (L8) at (0, 10.5) {};
\node[layerlabel=cloudcol] at (-8.3, 10.9) {L8};
\node[block=cloudcol, minimum width=3.2cm] (fleet) at (-5.5, 10.7) {Fleet Learning\\Engine};
\node[block=cloudcol, minimum width=3.0cm] (clouddb) at (-1.5, 10.7) {SOH/Degradation\\Model DB};
\node[block=cloudcol, minimum width=3.0cm] (patchmgr) at (2.2, 10.7) {Cybersecurity\\Patch Manager};
\node[block=cloudcol, minimum width=2.6cm] (csms) at (5.8, 10.7) {CSMS / OCPP\\OCPI Backend};
\node[note] at (0, 10.15) {TLS 1.3 / MQTT / HTTPS \quad|\quad Anonymized telemetry \quad|\quad CG-06};

\node[layer=otacol] (L7) at (0, 8.8) {};
\node[layerlabel=otacol] at (-8.3, 9.2) {L7};
\node[block=otacol, minimum width=2.8cm] (otaclient) at (-5.5, 9.0) {OTA Client\\(TLS 1.3)};
\node[block=otacol, minimum width=2.8cm] (sigverify) at (-1.8, 9.0) {ECDSA Signature\\Verification};
\node[block=otacol, minimum width=2.8cm] (dualbank) at (1.8, 9.0) {Dual-Bank\\Bootloader};
\node[block=otacol, minimum width=2.8cm] (rollback) at (5.5, 9.0) {Validation Window\\+ Rollback};
\node[note] at (0, 8.45) {Secure boot chain \quad|\quad Tamper-evident audit trail (UDS) \quad|\quad CG-04};

\node[layer=seccol] (L6) at (0, 7.1) {};
\node[layerlabel=seccol] at (-8.3, 7.5) {L6};
\node[block=seccol, minimum width=2.2cm] (hsm) at (-6.0, 7.3) {\textbf{HSM}\\(On-Chip)};
\node[block=seccol, minimum width=2.4cm] (aes) at (-3.0, 7.3) {AES-CMAC\\Engine};
\node[block=seccol, minimum width=2.4cm] (ecdsa) at (0, 7.3) {ECDSA Sign\\/ Verify};
\node[block=seccol, minimum width=2.4cm] (tls) at (3.0, 7.3) {TLS 1.3\\Accelerator};
\node[block=seccol, minimum width=2.4cm] (certmgr) at (6.0, 7.3) {Certificate\\Manager (P\&C)};
\node[note] at (0, 6.75) {Restricted API --- no key material leaks to upper layers \quad|\quad CG-01, CG-04, CG-06};

\node[layer=aicol] (L5) at (0, 5.4) {};
\node[layerlabel=aicol] at (-8.3, 5.8) {L5};
\node[block=aicol, minimum width=2.8cm] (ids) at (-5.5, 5.6) {Anomaly-Based\\IDS (CG-11)};
\node[block=aicol, minimum width=2.8cm] (crossval) at (-1.8, 5.6) {Sensor Cross-\\Validation (CG-07)};
\node[block=aicol, minimum width=2.8cm] (plating) at (1.8, 5.6) {Li-Plating\\Detection};
\node[block=aicol, minimum width=2.8cm] (rul) at (5.5, 5.6) {RUL / SOH\\Prediction};
\node[note] at (0, 5.05) {NPU / AURIX ML cores \quad|\quad \textbf{Advisory only} --- cannot override Safety Layer \quad|\quad CG-07, CG-11};

\node[layer=appcol] (L4) at (0, 3.7) {};
\node[layerlabel=appcol] at (-8.3, 4.1) {L4};
\node[block=appcol, minimum width=2.6cm] (soc) at (-5.5, 3.9) {SOC / SOH\\Estimation};
\node[block=appcol, minimum width=2.6cm] (balance) at (-1.8, 3.9) {Cell Balancing\\Control};
\node[block=appcol, minimum width=2.6cm] (thermal) at (1.8, 3.9) {Thermal Mgmt.\\Coordination};
\node[block=appcol, minimum width=2.6cm] (datalog) at (5.5, 3.9) {Data Logging\\/ Diagnostics};
\node[note] at (0, 3.35) {Core BMS algorithms \quad|\quad Bounded by Safety Layer hard limits};

\node[layer=commcol] (L3) at (0, 2.0) {};
\node[layerlabel=commcol] at (-8.3, 2.4) {L3};
\node[block=commcol, minimum width=2.6cm] (canfd) at (-5.8, 2.2) {CAN-FD + MAC\\(ISO 11898)};
\node[block=commcol, minimum width=2.6cm] (replay) at (-2.4, 2.2) {Replay Protect.\\(Seq. Counter)};
\node[block=commcol, minimum width=2.6cm] (uds) at (1.0, 2.2) {UDS / DoIP\\(ISO 14229)};
\node[block=commcol, minimum width=3.0cm] (iso15118) at (4.8, 2.2) {ISO 15118-20\\EVCC / SECC / P\&C};
\node[note] at (0, 1.65) {CG-01 (MAC) \quad|\quad CG-02 (Replay) \quad|\quad CG-05 (Auth. Diagnostics)};

\node[layer=safecol] (L2) at (0, 0.3) {};
\node[layerlabel=safecol] at (-8.3, 0.7) {L2};
\node[block=safecol, minimum width=2.2cm] (ovuv) at (-6.0, 0.5) {OV / UV\\Cutoffs};
\node[block=safecol, minimum width=2.2cm] (otsd) at (-3.2, 0.5) {Over-Temp\\Shutdown};
\node[block=safecol, minimum width=2.2cm] (imd) at (-0.4, 0.5) {Insulation\\Monitor (IMD)};
\node[block=safecol, minimum width=2.2cm] (contdiag) at (2.4, 0.5) {Contactor\\Diagnostics};
\node[block=safecol, minimum width=2.6cm] (piro) at (5.6, 0.5) {PIRO Dual-Path\\(CG-10)};
\node[note] at (0, -0.05) {ISO 26262 \quad|\quad Highest priority real-time partition \quad|\quad \textbf{Cannot be overridden}};

\node[layer=halcol] (L1) at (0, -1.4) {};
\node[layerlabel=halcol] at (-8.3, -1.0) {L1};
\node[block=halcol, minimum width=2.4cm] (adc) at (-5.8, -1.2) {ADC Channels\\(V, T, I)};
\node[block=halcol, minimum width=2.4cm] (gpio) at (-2.6, -1.2) {GPIO Drivers\\(Contactors)};
\node[block=halcol, minimum width=2.4cm] (cantx) at (0.6, -1.2) {CAN-FD\\Transceivers};
\node[block=halcol, minimum width=2.4cm] (busguard) at (3.8, -1.2) {Bus Guardian\\(CG-03)};
\node[block=halcol, minimum width=2.0cm] (emi) at (6.4, -1.2) {EMI Shield\\(CG-08)};
\node[note] at (0, -1.75) {Hardware Abstraction Layer \quad|\quad Deterministic peripheral access};

\node[draw=gray, fill=gray!5, rounded corners=2pt, minimum width=17.2cm, minimum height=1.0cm, line width=0.6pt] (HW) at (0, -2.8) {};
\node[font=\scriptsize\bfseries, text=gray, anchor=west] at (-8.3, -2.5) {HW};
\node[hwblock, minimum width=1.6cm] at (-6.5, -2.8) {BMU};
\node[hwblock, minimum width=1.6cm] at (-4.4, -2.8) {CMU};
\node[hwblock, minimum width=1.6cm] at (-2.3, -2.8) {VCU};
\node[hwblock, minimum width=1.8cm] at (-0.1, -2.8) {IO Ctrl.};
\node[hwblock, minimum width=1.8cm] at (2.1, -2.8) {Sensors};
\node[hwblock, minimum width=1.8cm] at (4.2, -2.8) {Cooling};
\node[hwblock, minimum width=1.8cm] at (6.3, -2.8) {PIRO};

\draw[<->, >=stealth, line width=0.5pt, cloudcol] (patchmgr.south) -- ++(0,-0.35);
\draw[->, >=stealth, line width=0.5pt, otacol] (sigverify.south) -- ++(0,-0.35);
\draw[->, >=stealth, line width=0.5pt, seccol] (aes.south) -- ++(0,-0.35);
\draw[->, >=stealth, line width=0.5pt, aicol, dashed] (ids.south) -- ++(0,-0.55) node[midway, right, font=\tiny\itshape, text=aicol] {alert};
\draw[->, >=stealth, line width=0.5pt, safecol] (piro.south) -- ++(0,-0.35);

\node[draw=gray, fill=white, rounded corners=2pt, inner sep=4pt,
      font=\scriptsize, align=left, anchor=north east] at (10, 10.9) {
    \textbf{Legend}\\[2pt]
    \textcolor{commcol}{$\longrightarrow$} Data flow\\
    \textcolor{aicol}{$\dashrightarrow$} Advisory\\
    CG-\textit{xx} = Cybersec. Goal
};

\end{tikzpicture}
\caption{Proposed security-by-design BMS software architecture. Each layer implements specific cybersecurity goals (CG) derived from the TARA. The AI engine (L5) produces advisory outputs only; the Safety Layer (L2) retains exclusive actuation authority.}
\label{fig:arch-sw}
\end{figure*}

The proposed software architecture (Fig.~\ref{fig:arch-sw}) contains eight
layers. The design follows four main principles. First, the Safety Layer has
priority over application, diagnostic, and AI outputs~\cite{iso26262-2012,hara}.
Second, safety-critical CAN-FD communication is authenticated and protected
against replay. Third, cryptographic keys are isolated inside the HSM. Fourth,
AI outputs are advisory and cannot directly actuate contactors, trigger PIRO,
or suppress safety alarms.

Table~\ref{tab:layers} summarizes the eight layers, their primary function, and
the cybersecurity goals each layer implements. The same structure is shown
graphically in Fig.~\ref{fig:arch-sw}. The remainder of this section describes
each layer from L1 (hardware) to L8 (cloud).

\begin{table}[t]
\centering
\caption{Eight-Layer Security-by-Design Software Architecture}
\label{tab:layers}
\scriptsize
\renewcommand{\arraystretch}{1.2}
\setlength{\tabcolsep}{3pt}
\begin{tabular}{@{}l p{4.1cm} l@{}}
\toprule
\textbf{Layer} & \textbf{Primary Function} & \textbf{CGs} \\
\midrule
L1 HAL                     & Deterministic peripheral access; bus guardian, EMI filtering & CG-03, 08 \\
L2 Safety Layer            & OV/UV, over-temp, insulation, contactor, PIRO; highest priority & CG-10 \\
L3 Comm.\ Middleware       & CAN-FD MAC, replay protection, authenticated UDS, ISO~15118-20 & CG-01, 02, 05 \\
L4 Application             & SOC/SOH estimation, balancing, thermal coordination, logging & --- \\
L5 AI Monitoring           & Anomaly IDS, sensor cross-validation, RUL/SOH (advisory only) & CG-07, 11 \\
L6 Security Services (HSM) & AES-CMAC, ECDSA, TLS, certificate and key storage & CG-01, 04, 06 \\
L7 OTA Pipeline            & Signed firmware, dual-bank boot, validation and rollback & CG-04 \\
L8 Cloud Telemetry         & Protected backend, fleet analytics, patch coordination & CG-06 \\
\bottomrule
\end{tabular}
\end{table}

L1 is the Hardware Abstraction Layer (HAL). It provides deterministic access to
Analog-to-Digital Converter (ADC) channels, General-Purpose Input/Output (GPIO),
CAN-FD transceivers, HSM registers, and hardware monitoring functions. Bus
guardian mechanisms, EMI filtering, shielding, and differential routing are
associated with this layer.

L2 is the Safety Layer. It implements overvoltage and undervoltage protection,
overtemperature shutdown, insulation fault response, contactor diagnostics, and
the PIRO dual-confirmation path. If a threshold violation is detected, this
layer has priority over upper-layer outputs.

L3 is the Communication Middleware. It implements CAN-FD authentication with a
truncated AES-CMAC and a freshness value per safety-critical frame, following the
AUTOSAR Secure Onboard Communication (SecOC) approach~\cite{autosar_secoc}, plus
authenticated UDS diagnostics and ISO~15118-20 charging communication.
Safety-critical frames are verified before being delivered to upper layers.
Because each protected frame carries MAC and freshness bytes that consume part of
the 64-byte CAN-FD payload, authentication is applied selectively to
safety-critical frames to bound the payload and bus-load overhead.

L4 is the Application Layer. It contains SOC/SOH estimation, balancing, thermal
management coordination, contactor sequencing, diagnostics, and data logging.
Actuator requests from this layer remain bounded by the Safety Layer.

L5 is the AI-based monitoring layer. It hosts two classes of model. The first is
a physics-informed consistency model: reduced electrochemical and
equivalent-circuit models predict the expected voltage, current, and temperature
of each module, and a measured value that deviates beyond a calibrated residual
band is flagged for cross-validation. The second is a statistical anomaly
detector for CAN-FD traffic. It is trained offline on nominal bus behavior and,
at runtime, scores live frames using features such as frame frequency, payload
statistics, byte-level entropy, and inter-arrival times. The same layer also
supports lithium-plating warning, Remaining Useful Life (RUL) estimation, and SOH
model support. All L5 outputs are advisory alerts. They are forwarded to the
Safety Layer and to diagnostics, but they cannot actuate any contactor, trigger
PIRO, or suppress a safety alarm. L5 is presented as a design proposal: its
structure and interfaces are specified here, but its detection rate, false-alarm
behavior, and latency are not yet evaluated and are part of the validation work
in Section~\ref{sec:limitations}.

L6 is the Security Services Layer implemented through the HSM. It provides
AES-CMAC, ECDSA verification, Transport Layer Security (TLS) support, certificate
management, and protected key storage. No upper layer can read raw key material.

L7 is the OTA Pipeline. Firmware packages are downloaded through protected
channels, verified before activation, and deployed using a dual-bank bootloader.
If validation fails, the system can roll back to the previous image. OTA events
are logged for auditability.

L8 is the Cloud Telemetry Layer. It manages protected backend communication,
telemetry upload, fleet analytics, patch coordination, and federated learning
support. Sensitive cell-level data is anonymized or aggregated where possible.

The traceability matrix (Table~\ref{tab:tara-to-arch}) links each cybersecurity
goal to its implementing layer. For example, message authentication and replay
protection are implemented in L3 and supported by L6; secure boot is handled by
L6 and L7; sensor cross-validation and IDS are implemented in L5 and interpreted
through L2; and PIRO integrity is implemented through L2 and dedicated hardware.

\begin{table}[t]
\centering
\caption{Cybersecurity Goal to Architectural Layer Traceability}
\label{tab:tara-to-arch}
\scriptsize
\renewcommand{\arraystretch}{1.15}
\setlength{\tabcolsep}{3pt}
\begin{tabular}{@{}l l l@{}}
\toprule
\textbf{CG} & \textbf{Implementing Layer} & \textbf{Mechanism} \\
\midrule
CG-01 & L3 Communication Middleware & CAN-FD AES-128 CMAC \\
CG-02 & L3 Communication Middleware & Monotonic counter + timestamp \\
CG-03 & L1 HAL + L3 Middleware      & HW bus guardian \\
CG-04 & L6 Security + L7 OTA        & ECDSA-256 + dual-bank boot \\
CG-05 & L3 + L6                     & UDS challenge-response \\
CG-06 & L6 + L8 Cloud               & TLS~1.3 mutual auth \\
CG-07 & L5 AI Engine + L2 Safety    & Electrochemical cross-validation \\
CG-08 & L1 HAL (HW design)          & Differential routing, ADC filter \\
CG-09 & Manufacturing (HW)          & IC auth, golden-reference test \\
CG-10 & L2 Safety + Dedicated HW    & Dual-confirm hardwired PIRO path \\
CG-11 & L5 AI Engine + L2 Safety    & Anomaly-based CAN-FD IDS \\
\bottomrule
\end{tabular}
\end{table}

\section{Architecture Comparison}
\label{sec:comparison}

The proposed architecture is compared with centralized, modular, and distributed
BMS baselines (Table~\ref{tab:arch-comparison-security}), assuming the baselines
do not provide full traceability from all retained threat scenarios to
cybersecurity goals and implementation layers.

The centralized baseline omits authenticated CAN-FD communication, replay
protection, AI-supported anomaly detection, PIRO dual confirmation, and
systematic OTA rollback. The modular baseline~\cite{VYKUNTARAO20231538} adds
scalability and some local protections, and the distributed baseline adds fault
containment, but neither addresses all communication and backend risks, and both
increase the number of nodes requiring authentication, secure updates, and
monitoring. Within these assumptions, the proposed architecture provides broader
design-time coverage because each retained threat scenario is associated with at
least one cybersecurity goal and one architectural countermeasure.

The comparison is not intended to rank BMS topologies in isolation: any baseline
can be strengthened by adding the same mechanisms during design. The relevant
difference is the traceability process, which lets a reviewer follow each asset
through its threats, cybersecurity goals, and implementation layers.

\begin{table}[t]
\centering
\caption{Security Posture: Proposed vs.\ Conventional BMS Architectures}
\label{tab:arch-comparison-security}
\scriptsize
\renewcommand{\arraystretch}{1.15}
\setlength{\tabcolsep}{3pt}
\begin{tabular}{@{}l c c c c@{}}
\toprule
\textbf{Security Capability} & \textbf{Centr.} & \textbf{Mod.} & \textbf{Distr.} & \textbf{Prop.} \\
\midrule
CAN-FD MAC authentication       & --    & --    & --    & \checkmark \\
Replay protection (counters)     & --    & --    & --    & \checkmark \\
Hardware bus guardian             & --    & --    & $\sim$& \checkmark \\
Secure boot (HSM-backed)         & --    & $\sim$& $\sim$& \checkmark \\
AI-based IDS (CG-11)             & --    & --    & --    & \checkmark \\
Sensor cross-validation (CG-07)  & --    & --    & --    & \checkmark \\
PIRO dual-confirmation (CG-10)   & --    & --    & --    & \checkmark \\
OTA with rollback                & --    & $\sim$& $\sim$& \checkmark \\
Full TARA-driven traceability    & --    & --    & --    & \checkmark \\
\midrule
\textbf{Design-time coverage}    & Low   & Partial & Partial & \textbf{Full$^\dagger$} \\
\bottomrule
\multicolumn{5}{@{}p{8.5cm}}{\footnotesize $\sim$ = partial; -- = absent.
$^\dagger$ Full coverage holds \emph{by construction}: the architecture assigns at
least one countermeasure to each of the 47 retained threats. It denotes design-time
coverage, not validated residual-risk reduction. Baseline coverage is indicative,
reflecting only the capabilities each architecture provides.}
\end{tabular}
\end{table}

\section{Representative Threat Scenarios}
\label{sec:scenarios}

Three scenarios illustrate how the countermeasure chains combine across layers.
For \emph{BMU-to-PIRO tampering}, where an attacker on the CAN-FD bus injects a
forged PIRO activation or suppresses a legitimate one, the chain uses the
dedicated hardwired PIRO path with dual confirmation (BMU plus an independent
safety monitor), authenticated CAN-FD intent messages, replay protection, and
anomaly monitoring of PIRO-related traffic. For \emph{firmware injection into the
CMU chain}~\cite{10891765}, where malicious firmware falsifies measurements or
hides overheating, the chain combines signed firmware, secure boot, authenticated
UDS reprogramming, bus containment, degraded safe operation, and runtime sensor
consistency checking in the AI layer. For \emph{telemetry exfiltration through the
backend channel}, where missing mutual authentication lets an attacker intercept
cell-level data or redirect communication to an untrusted endpoint, the chain
uses TLS~1.3 with mutual authentication, certificate
management~\cite{ISO15118-20:2022}, endpoint validation, telemetry anonymization,
and anomaly monitoring of backend connections.

\section{Limitations}
\label{sec:limitations}

The proposed architecture provides design-time coverage through a
TARA-to-architecture mapping; it does not prove complete risk elimination.
Hardware-in-the-Loop testing, timing measurements, fault injection, penetration
testing, and realistic communication-load experiments are required to validate
the countermeasures. The TARA ratings also depend on the selected assumptions,
attacker model, vehicle platform, diagnostic policy, and backend deployment.

A further limitation concerns the AI monitoring layer and its sensitivity to
battery state. Its anomaly thresholds must be adapted to battery chemistry, pack
configuration, sensor tolerances, temperature, and ageing, so it is treated as a
diagnostic support function rather than an independent safety mechanism. The TARA
outcome itself, namely the asset list, retained scenarios, risk ratings, and
cybersecurity goals, is governed by the architecture, its interfaces, and the
attacker model, and does not depend on the instantaneous state of charge or pack
degradation; the design-time coverage reported here therefore holds across the
battery's service life. The AI layer's detection performance, by contrast, is
state-dependent: SOC, temperature, and SOH shift the nominal signatures and the
residual bands used for cross-validation and anomaly detection, so at low SOC,
high charge or discharge rates, or advanced ageing a legitimate signal can raise
false positives while a genuine fault signature can be masked. Detection
thresholds must therefore be scheduled by SOC, temperature, and SOH, a further
reason the AI layer stays advisory while the deterministic Safety Layer, whose
fixed thresholds are independent of battery state, retains exclusive actuation
authority.

Two further points bound the present claims. First, as a design target the L5
detection latency should stay within the diagnostic cycle and well below the
Safety Layer's deterministic reaction time, so that an advisory alert can
accompany, without ever delaying, the safe-state response. Second, design-time
coverage establishes that each retained threat has an assigned countermeasure,
not that every countermeasure is sufficient against its threat; demonstrating
sufficiency and quantifying residual risk require the validation steps above.

\section{Conclusion}
\label{sec:conclusion}

This paper presented a security-by-design BMS architecture derived from an
ISO/SAE~21434-oriented TARA. The analysis considered 14~assets and retained
47~high-severity threat scenarios affecting communication links, sensing
elements, control units, actuators, diagnostics, firmware integrity, and
backend connectivity. From these results, 11~cybersecurity goals were mapped
to an eight-layer architecture.

The proposed design integrates authenticated CAN-FD communication, replay
protection, HSM-backed secure boot, authenticated diagnostics, secure OTA,
protected telemetry, PIRO dual confirmation, sensor cross-validation, and
anomaly detection. The AI layer supports monitoring and diagnostics, but
remains advisory so that safety-critical actuation stays under the authority
of the ISO~26262-oriented Safety Layer.

Future work will focus on Hardware-in-the-Loop validation, timing analysis,
fault-injection experiments, penetration testing, and standardized cybersecurity
test cases aligned with ISO/SAE~21434 and UNECE~R155.

\bibliographystyle{IEEEtran}
\bibliography{bibliography}

\end{document}